# Towards Sex and Gender Equity in Brain Foundation Models: Going Beyond Data Balance

Karim Jerbi[1,2,3,4,*], Vanessa Hadid [2,5,*], Maroussia Lévesque[6], Islem Rekik[7], Tegan Maharaj[3,8] and Robert-Paul Juster[9,10,11]

*Affiliations*

[1] Cognitive and Computational Neuroscience Laboratory, Université de Montréal, QC, Canada
[2] Psychology Department, Université de Montréal, QC, Canada
[3] MILA (Quebec Artificial Intelligence Institute), Montreal, QC, Canada
[4] Centre UNIQUE (Quebec Neuro-AI Research Center), Montreal, QC, Canada
[5] McGill University Health Centre, Montréal, QC, Canada
[6] Harvard Law School, Harvard University, Cambridge, MA, USA
[7] BASIRA Lab, Imperial College London, London, UK
[8] Department of Decision Science, HEC Montréal, QC, Canada
[9] Center on Sex*Gender, Allostasis and Resilience, Canada
[10] Research Center of the Montreal Mental Health University Institute, Canada
[11] Department of Psychiatry and Addiction, University of Montreal, Canada

* These authors contributed equally to this work

✉ Corresponding author:
Prof Karim Jerbi
Mila, Quebec AI Institute
6666 Rue Saint-Urbain,
Montréal, QC H2S 3H1, Canada
E-mail: karim.jerbi@umontreal.ca

# Abstract

Brain foundation models (BFMs) learn general representations of brain structure and function from vast collections of scans and recordings. By design, a single BFM serves as the backbone of numerous scientific and clinical applications. Sex and gender biases embedded during pretraining can therefore propagate widely, distorting research findings and reinforcing inequities in care. Balancing pretraining cohorts addresses only part of this risk. Typically, building a BFM can suppress neural patterns that contribute little to its pretraining. Yet these features may turn out to be crucial for subsequent predictions in new tasks. Both the extent of this information loss and its impact on predictive accuracy may vary across populations. We propose an experimental framework to assess how population coverage, pretraining and fine-tuning shape sex and gender disparities in performance. As standards for BFMs take shape, we outline a five-pillar roadmap that integrates technical safeguards, neuroethics and data governance to prevent, detect and mitigate inequities from pretraining to deployment.

# 1. Introduction

Brain foundation models (BFMs) promise to transform neuroscience and clinical medicine. By learning general representations of brain structure and function from large collections of brain data, a single BFM can be adapted, with or without fine-tuning, to address a remarkable range of scientific and clinical questions, many of which may have yet to be formulated at the time of pretraining[1]. Yet the very principle that makes foundation models so powerful also creates a largely overlooked risk. Sex and gender biases embedded in a single pretrained model may propagate across numerous applications. Assessing this risk raises two fundamental questions. How adequately do pretraining datasets reflect the sex and gender diversity of the populations these models are intended to serve? And even when these populations are equally represented, could the way BFMs distil brain data into reusable representations compromise the accuracy of subsequent predictions more for some groups than for others?

The principle underlying BFMs is perhaps most familiar from large language models (LLMs). From vast corpora of unlabelled text, LLMs learn the statistical regularities of language and the hierarchical structure through which words combine into phrases and sentences[2,3]. Much as LLMs learn the structure of language, BFMs learn from neural recordings how brain activity is organized across space and time (Fig. 1). REVE, a recent foundation model gaining prominence in electroencephalography (EEG) research, illustrates the versatility of this approach. Pretrained on over 60,000 hours of recordings from 25,000 individuals across 92 datasets, REVE has been evaluated across 10 downstream tasks, ranging from sleep staging to motor imagery classification and emotion recognition[4,5]. Similar advances are underway across neuroimaging modalities, including magnetoencephalography (MEG)[6,7] and magnetic resonance imaging (MRI)[8–10]. Such versatility invites a deceptively simple assumption. If a model generalizes so well across such diverse tasks, why should it not generalize equally well across diverse populations? Yet a BFM could excel at predicting sleep stages, for instance, while consistently making more errors for one population than for another. Mistaking versatility across tasks for equitable performance across populations is what we call the ‘one-size-fits-all’ trap.

What makes the ‘one-size-fits-all’ trap particularly consequential for sex and gender equity is that predicting the same outcome equally well across populations may require a model to recognize different patterns of brain activity in different individuals. Throughout life, the dimensions of biological sex and sociocultural gender interact to shape brain organization, susceptibility to disease and response to treatment[11,12], with implications for conditions as diverse as Alzheimer’s disease, depression and autism[13–15]. As Cirillo et al.[16] emphasized, a central challenge for biomedical AI is to mitigate discriminatory biases while preserving clinically meaningful differences between individuals. The emergence of foundation models changes the scale of this challenge. A bias embedded in a single pretrained representation may be inherited by an entire family of scientific and clinical applications[17,18]. Clinical evaluations of LLMs offer an early warning. For patients with identical symptoms and medical histories, changing only their sociodemographic characteristics can alter the course of care these models recommend[19]. In neuroscience, the implications may extend to our very understanding of human brain diversity. If BFMs become widely used reference points for interpreting individual differences in brain structure and function, what is statistically common in their training populations could gradually come to define what is considered biologically normal[18].

Yet whose brains would define that norm? To meet the considerable data requirements of pretraining, researchers often pool datasets originally assembled for diverse purposes, raising important questions of consent, governance, stewardship and downstream reuse[18,20]. Despite established reporting guidelines[21], systematic documentation of sex and gender remains inconsistent across neuroimaging studies[22,23]. In Open-fMIND, for instance, a pretraining resource drawing on functional MRI data from 322 studies, information on sex could be recovered for only 69.4% of the 11,379 participants[24]. Even if sex were recorded for every participant, that information alone would reveal little about how well individuals of different gender identities, including transgender and nonbinary people, were represented (**Glossary 2**).

Knowing whose brains a BFM learns from tells us little about which individual differences it preserves. In neuroimaging, clinical prediction accuracy can differ by sex assigned at birth; that is, between females and males even when training data are balanced for age and sex[25]. Consider how this might arise in BFMs. The strength of a brain rhythm may be highly predictive of treatment response yet of little use in reconstructing hidden segments of a recording, a common objective of self-supervised pretraining. The model’s numerical representations, known as embeddings (**Glossary 1**), may capture this variation more faithfully in one population than in another. Even an equal loss of information could disproportionately impair predictions in the population for which the rhythm is more informative.

A disparity in clinical performance alone cannot tell us whether to change the data a model learns from, the way it learns from them, or both. In this Perspective, we propose an experimental framework to disentangle two potential sources of sex and gender inequity in BFMs: inadequate population coverage during pretraining and the unequal clinical consequences of information loss during representation learning. We build on this framework to propose a five-pillar roadmap for developing and evaluating equitable BFMs, with particular attention to women as well as transgender and nonbinary populations. Addressing these challenges is particularly timely, before biases embedded in shared pretrained models propagate across a new generation of scientific and clinical applications.

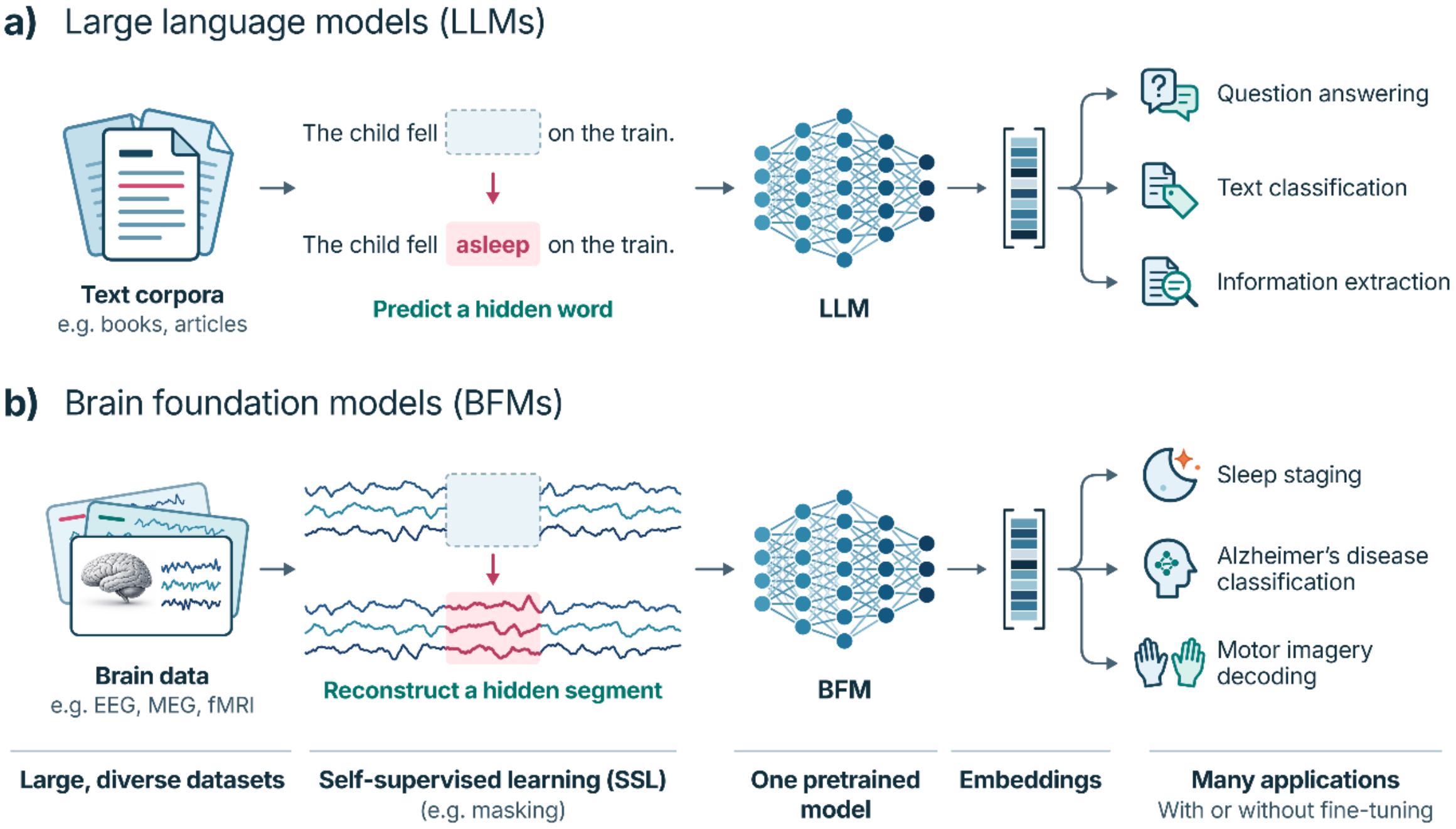

**Figure 1. Common principles underlying foundation models for language and brain data. a**, Large language models (LLMs) can learn the structure of language by predicting words deliberately hidden within sentences. **b**, Brain foundation models (BFMs) can similarly learn how brain activity is organized across space and time by reconstructing hidden segments of neural recordings. In this form of self-supervised learning (SSL, cf. **Glossary 1**), known as masking, predictions (pink) are compared with the original data. The resulting models encode new inputs as numerical representations, known as embeddings, that can support diverse downstream applications, with or without fine-tuning.

## 2. Two sources of sex and gender inequity in brain foundation models

The promise of BFMs lies in their ability to transfer what they learn during pretraining to new scientific and clinical applications, with or without further fine-tuning. Whether people of different sexes and genders benefit equally from this transfer depends both on whose data shaped the model and on how effectively it represents neural variation in new individuals (Fig. 2).

### 2.1. Inadequate population coverage (Type 1 failure)

When a population is underrepresented in pretraining data, a BFM has fewer opportunities to learn the range of neural variation within that population. A pretraining dataset might, for instance, include substantially fewer female than male participants (Fig. 2a). Even with equal numbers overall, older women or women with particular health conditions may remain underrepresented. Repeatedly scanning the same individuals increases the volume of data without capturing additional variation between individuals. Assessing population coverage therefore requires considering how sex and gender intersect with age, health status and other characteristics relevant to the intended application[26].

Sometimes the extent of underrepresentation is itself unknown. If source studies recorded sex without asking about gender identity, transgender and nonbinary people may have contributed data without researchers being able to establish how well they were represented[27]. Where coverage is uncertain, investigators should document what was measured and where information is missing. Where a gap is established, targeted recruitment can improve coverage.

A BFM need not encounter every population or clinical condition during pretraining to generalize successfully. Where coverage is limited or uncertain, however, establishing how well the model serves these populations requires independent evaluation in sufficiently large samples to obtain reliable estimates of performance within each group[26].

### 2.2. Unequal consequences of information loss (Type 2 failure)

Even with adequate population coverage, a BFM may overlook neural features that prove crucial for a downstream application. The challenge lies partly in the very ambition of foundation models to learn representations that generalize across a wide range of applications. What makes a neural feature useful during self-supervised pretraining may bear little relation to what makes it informative for a subsequent scientific or clinical question.

In EEG, for example, the choice of which portions of a recording to mask during pretraining can influence subsequent prediction performance[28]. Research on contrastive learning, another widely used approach to self-supervised learning, has identified a phenomenon known as feature suppression, whereby models preferentially learn features that readily satisfy their training objective at the expense of others[29,30]. A BFM may also fail to generalize to features that were rarely or never encountered during pretraining.

Such limitations become an equity concern when their consequences differ across populations. Crucially, a neural feature need not distinguish between sexes or genders for its loss to contribute to sex or gender inequity. This can occur in two distinct ways:

**Type 2a failure:** Unequal capture of predictive features. Imagine a single BFM pretrained on equal numbers of participants from two populations. In a new clinical dataset, the strength of a brain rhythm predicts treatment response equally well in both. In one population, the rhythm is visible across several neighbouring electrodes. In the other, it is largely confined to one. A simple analogy illustrates how the same transformation could affect these recordings differently (Fig. 2b). Averaging across five electrodes largely preserves the distributed rhythm but substantially attenuates the focal one. At comparable noise levels, individual differences in rhythm strength may consequently become harder to detect in the second population.

A single BFM, pretrained on balanced data and applying the same transformation to every recording, can nevertheless capture predictive neural variation more faithfully in one population than in another.

**Type 2b failure:** Unequal consequences of comparable information loss. A neural feature can be equally poorly represented in two populations yet matter considerably more for prediction in one. In a study of 822 patients with acute ischaemic stroke, Bonkhoff et al.[31] found that a particular pattern of lesions in the left posterior circulation was more strongly associated with subsequent functional outcomes in women than in men. If a BFM overlooked this pattern to the same extent in both groups, its loss could compromise prediction more severely in women. The observed finding concerns the prognostic value of the lesion pattern. How faithfully a BFM captures it remains an empirical question.

### 2.3. From representation learning to equitable transfer

These two sources of inequity may interact. Limited exposure to a population during pretraining could itself compromise how effectively a BFM captures neural variation in new individuals from that population.

How the model is subsequently used may determine whether these disparities persist. A predictor trained on frozen embeddings cannot recover information entirely absent from them. Fine-tuning, however, gives the BFM another opportunity to learn from the downstream recordings, potentially capturing previously overlooked or unfamiliar features.

A central question for sex and gender equity is therefore whether different populations benefit equally from pretraining and whether subsequent adaptation mitigates or exacerbates existing disparities.

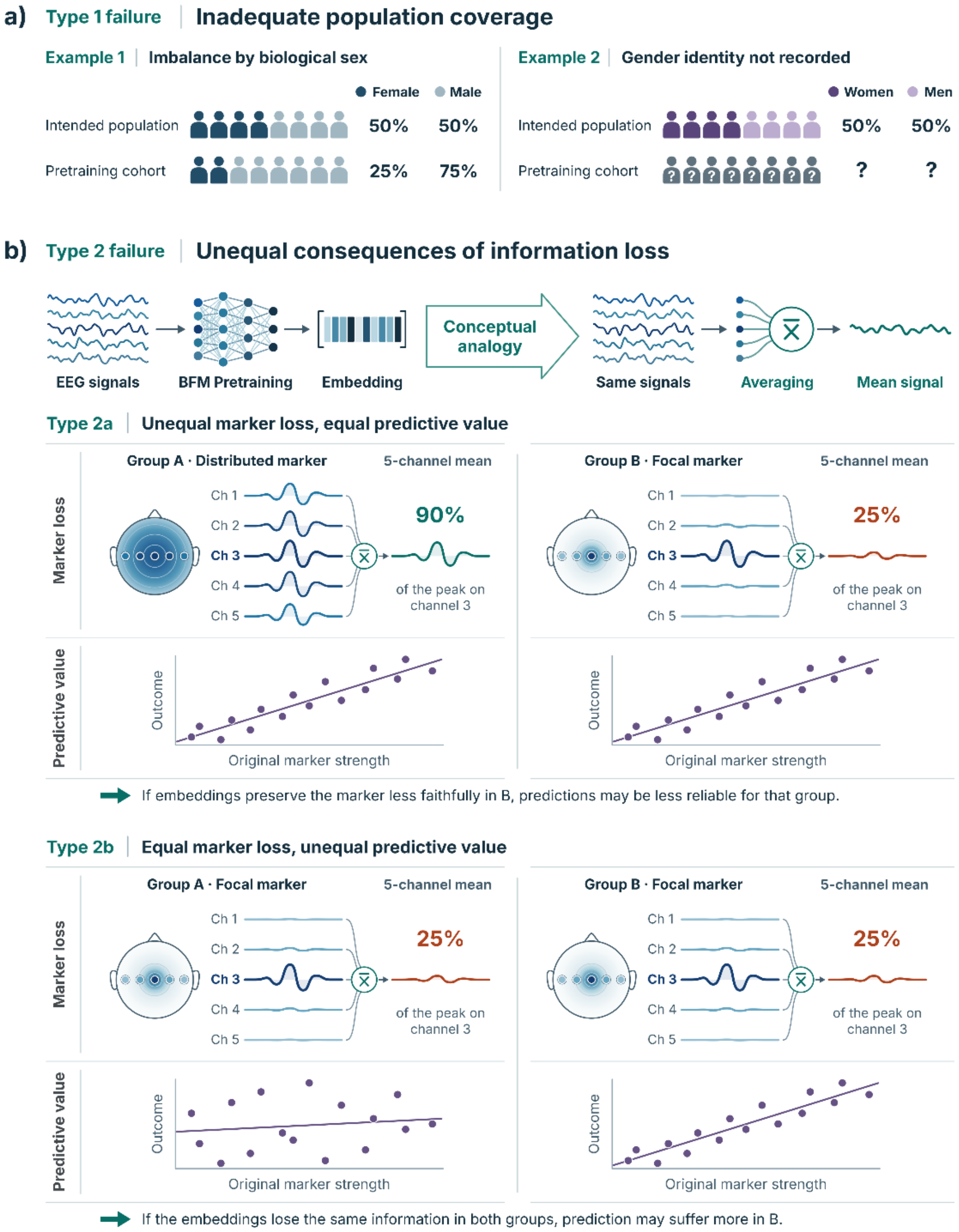

**Figure 2 | Two potential sources of sex and gender inequity in brain foundation models. a,** Type 1 failure — inadequate population coverage. In Example 1, female participants constitute 50% of the intended population but only 25% of the pretraining cohort. In Example 2, gender identity was never recorded, leaving coverage unknown for each gender group. **b,** Type 2 failure: unequal consequences of information loss. Through self-supervised pretraining, a BFM learns to encode EEG recordings as numerical representations (embeddings). Averaging five channels within each recording illustrates how a shared transformation can attenuate a neural marker. Purple points show how the original marker relates to an outcome across individuals. The outcome need not be known during pretraining. Even when groups are equally represented during pretraining, information loss can disproportionately impair prediction in two ways. **2a**, The marker is equally predictive in both groups. At comparable noise levels, greater attenuation in B may obscure individual differences. **2b,** The marker is equally attenuated in both groups, but its loss may impair prediction more in B, where it is more informative.

# 3. Sex and gender equity in BFMs: emerging evidence and persistent gaps

Incomplete sociodemographic reporting can make even a Type 1 failure difficult to detect. In a recent study, Barbano et al.[24] could establish the recorded sex of only 69.4% of the 11,379 participants in Open-fMIND. Yet, in an independent cohort of 955 young adults, sex was highly predictable from the embeddings of an fMRI foundation model pretrained on these data (AUROC = 0.945). The same embeddings were also used to predict cognitive performance. A model could, however, be remarkably good at predicting a person’s sex while predicting cognitive performance considerably more accurately in one sex than in the other. As the authors reported cognitive prediction performance for the cohort as a whole, whether both groups benefited equally from these representations remains unknown.

Direct evaluations of BFMs across sociodemographic groups are beginning to emerge. MORGOTH, an EEG foundation model pretrained on recordings from 14,500 patients, 50% of whom were female, exhibited some sex-related differences in performance despite this balance, although fewer than competing models on the same benchmark[32]. By contrast, Brainfound, a multimodal foundation model for brain imaging, showed comparable performance in male and female patients when delineating cerebral haemorrhages on CT scans[33]. Neither evaluation establishes how these models perform across gender identities.

An important question remains. To what extent does pretraining itself contribute to the disparities observed downstream? Recent experiments comparing EEG foundation models trained on the same data with different self-supervised objectives show that the choice of objective influences which applications benefit most from pretraining. Even the relative performance of these models can change following fine-tuning[34]. Whether these benefits also vary systematically across populations remains poorly understood. Addressing this question requires determining both how much each population gains from pretraining relative to training from scratch and whether subsequent fine-tuning narrows or widens any disparities.

# 4. An experimental framework for assessing equitable transfer in brain foundation models

Consider a neural feature that helps predict an individual's cognitive performance or response to treatment. A BFM may have encountered this feature during pretraining and learned to capture it in its representations. Alternatively, the feature may have been present but overlooked during pretraining or entirely absent from the pretraining data. In all three scenarios, pretraining may confer an advantage over learning from scratch. A BFM that has learned to represent the strength of a brain rhythm in different regions, for instance, may readily capture a previously unseen asymmetry between them. Fine-tuning may further enable the model to learn features that initially escaped its attention.

However, the central question for sex and gender equity is whether these benefits extend equally across populations. Understanding where disparities arise and whether they can be mitigated requires examining both the representations learned by BFMs (intrinsic bias) and the behaviour of downstream applications (extrinsic bias). Research on language models suggests that measures of the former do not consistently predict the latter[35,36].

## 4.1. How does population coverage influence downstream performance?

To be able to investigate the consequences of inadequate population coverage (Type 1 failure), BFM developers should document the sex and gender composition of pretraining datasets, including gaps in demographic information. Both model developers and downstream users should evaluate predictive performance across the entire test cohort and separately within each relevant population (Fig. 3a). Aggregate performance can conceal substantial disparities between groups[26].

Where sufficient data and computational resources permit, developers could further investigate the contribution of population coverage by pretraining otherwise identical models on datasets with systematically varying demographic composition. Keeping cohort size, recording volume, acquisition conditions and pretraining procedures comparable would help isolate the effects of population coverage. Similar experiments in cardiac MRI foundation models suggest that rebalancing pretraining data alone may be insufficient to eliminate sex-related disparities[37].

Researchers and clinical teams adopting existing BFMs should consult available documentation on population coverage and independently assess performance in their intended populations. Limited access to pretraining data may constrain their ability to explain a disparity, but should not prevent them from detecting it.

## 4.2. Who benefits from pretraining and fine-tuning?

Suppose a BFM predicts treatment response more accurately in women than in men. Did pretraining contribute to this disparity, leave it unchanged or reduce a disparity that would otherwise have been greater?

To address this question, we recommend comparing three approaches using the same downstream recordings, prediction targets and participant-level training and test partitions (Fig. 3b). In linear probing, the pretrained BFM remains frozen while a simple linear model is trained on its embeddings to predict the outcome of interest. This reveals how readily the learned representations support prediction without further adaptation of the BFM. Fine-tuning the BFM allows these representations to adapt to the application. Training a model of identical architecture from scratch provides a reference against which to quantify the benefits of pretraining[38,39].

These comparisons can reveal differences that final prediction accuracy alone conceals. In the hypothetical example in Fig. 3b, fine-tuning improves accuracy over frozen representations by three percentage points in one population and eleven in the other, narrowing the performance gap from thirteen to five percentage points. Yet the same five-point gap was already present when training from scratch. Both populations ultimately gained thirteen percentage points from pretraining.

Fine-tuning may also distort previously useful representations[40], potentially introducing or exacerbating disparities. Investigators should therefore assess both absolute performance and the gains associated with pretraining and adaptation within each population, reporting their uncertainty and using measures appropriate to the intended application.

## 4.3. Why might some populations benefit less?

Determining who benefits from pretraining requires no prior knowledge of which neural features support prediction. Where candidate features can be identified, however, they offer an opportunity to investigate the mechanisms underlying unequal benefits.

The central experimental principle is to examine the same downstream recordings before and after their transformation into BFM embeddings. Consider a brain rhythm whose strength may predict treatment response. Researchers could measure its strength directly from each patient's EEG and establish its predictive value within each population. They could then assess how accurately a simple statistical model, known as a probe, can recover this measurement from the corresponding embeddings[41].

A rhythm that is equally predictive in both populations but less readily recovered in one would suggest a Type 2a failure. Comparable difficulties in recovering a rhythm that is substantially more predictive in one population would suggest a Type 2b failure. In either case, researchers could examine whether supplementing the embeddings with the directly measured feature improves prediction disproportionately in one population.

Note that poor recovery with a particular probe alone cannot establish that a feature is absent from the embeddings[42]. Repeating the analysis after fine-tuning could nevertheless reveal whether improvements in prediction coincide with greater accessibility of previously overlooked neural features, and whether these improvements extend equally across populations.

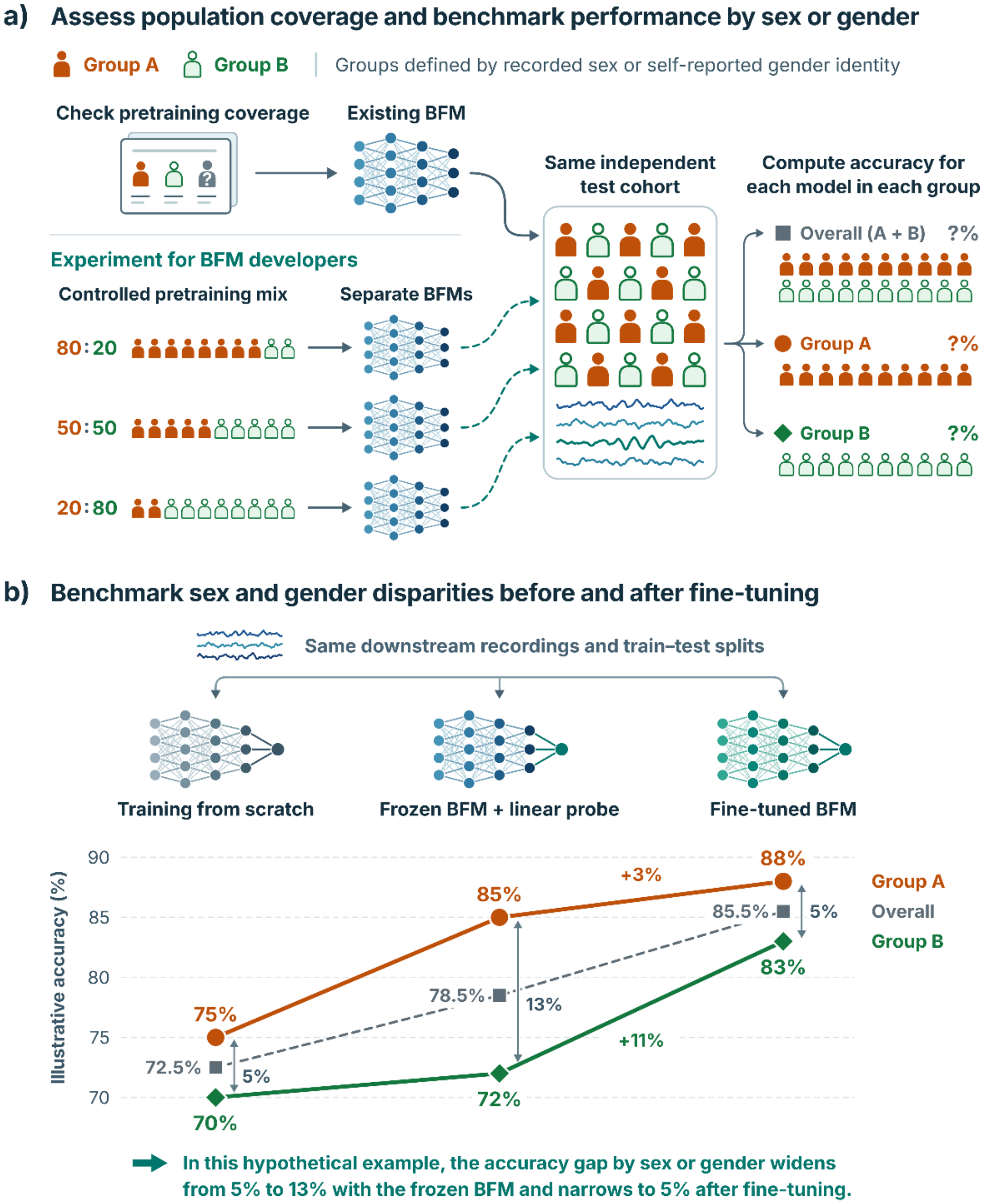

**Figure. 3. An experimental framework for assessing equitable transfer in brain foundation models. a,** Population coverage. Document the demographic composition of brain foundation model (BFM) pretraining datasets. Where feasible, developers can systematically vary the proportions of Groups A and B while matching sample size, recording volume and training conditions. Evaluate each model in the same independent test cohort, calculating accuracy across all participants and separately within each group. Groups may be defined by recorded sex or self-reported gender identity in separate analyses. **b,** Benefits of pretraining and fine-tuning. Compare three approaches using identical downstream recordings and participant-level training and test partitions. In this hypothetical example, linear probing of frozen BFM embeddings improves overall accuracy from 72.5% to 78.5% relative to training from scratch, yet widens the group gap from 5 to 13 percentage points. Fine-tuning benefits Group B more than Group A, restoring the original five-point gap. All values are illustrative and do not establish a general trend.

# 5. A five-pillar roadmap for sex- and gender-aware brain foundation models

Having identified two potential sources of sex and gender inequity in BFMs and proposed an experimental framework for investigating them, we now turn to a practical question: What should BFM developers, researchers and clinical teams do differently to prevent, detect and mitigate these inequities? The stakes extend beyond predictive performance. BFMs raise fundamental neuroethical questions about whose neural data inform these models, which individual differences they preserve and who ultimately benefits from their use. Addressing these questions requires integrating technical safeguards with responsible data governance and meaningful participation by affected communities. When BFMs inform healthcare decisions, disparities may also raise concerns about unlawful discrimination, even when identical procedures are applied to all patients (Box 1). We propose five complementary pillars to guide intervention throughout the BFM lifecycle, beginning with pretraining (Fig. 4 and Table 1).

## 5.1. Broaden population coverage (Pillar 1)

Efforts to increase the scale of BFM pretraining datasets should be accompanied by systematic assessments of whose brains they represent. Developers should examine how sex and gender intersect with age, health status and other characteristics relevant to the intended applications[26]. Documented gaps should guide targeted recruitment and data-sharing initiatives. For existing BFMs, populations whose representation is limited or uncertain should be prioritized for independent validation and, where appropriate, targeted fine-tuning.

## 5.2. Standardize sex- and gender-related metadata (Pillar 2)

Researchers should document which sex- and gender-related variables were collected, how they were defined and measured, and how much information is missing[12,21,27]. Where hormone therapy and/or reproductive considerations are relevant, for instance, exposure (e.g., years of use) or milestones (e.g., age of menarche or menopause) should be recorded directly (Glossary 2). Importantly, collecting information to assess equity does not imply that it should also be supplied to the model. Gender identity may be essential for evaluating performance in transgender and nonbinary populations without ever serving as a model input.

## 5.3. Design and adapt models to mitigate bias (Pillar 3)

Developers should investigate whether alternative pretraining strategies reduce disparities in how BFMs represent neural variation. In EEG, for example, changing which portions of a recording are masked during pretraining can influence downstream performance[28]. Whether such choices systematically favour particular populations remains to be established.

Another avenue is conditioning, whereby relevant biological or sociocultural information is supplied to the model alongside brain data. Its value should be assessed for each application by comparing otherwise equivalent models with and without these inputs. Targeted fine-tuning may offer further opportunities to mitigate disparities.

Recent work in LLMs suggests that targeted concept unlearning can reduce intrinsic gender bias and improve downstream fairness[43]. Its applicability to BFMs warrants investigation. The challenge is to reduce discriminatory biases while preserving individual differences that matter for scientific and clinical prediction.

### 5.4. Audit performance throughout the model lifecycle (Pillar 4)

BFM developers should assess intrinsic bias in learned representations and report performance across sex and gender groups for each downstream benchmark. Researchers adopting these models should independently establish who benefits from pretraining and fine-tuning in their intended applications (Fig. 3). Audits should report subgroup sample sizes, performance estimates and their uncertainty, including calibration for clinical risk prediction. Following deployment, clinical teams should monitor whether disparities emerge or change as patient populations, acquisition protocols and models evolve[44].

### 5.5. Embed inclusive governance and accountability (Pillar 5)

Women as well as transgender and nonbinary people should participate in decisions about which populations to recruit, which outcomes to predict and which errors carry the greatest consequences. Such participation should extend from research design to clinical deployment[45]. Institutions should establish clear responsibilities for investigating disparities and implementing corrective measures. Given the widespread reuse of pretrained models, a disparity identified in one application should prompt investigation of whether it recurs in others built on the same BFM.

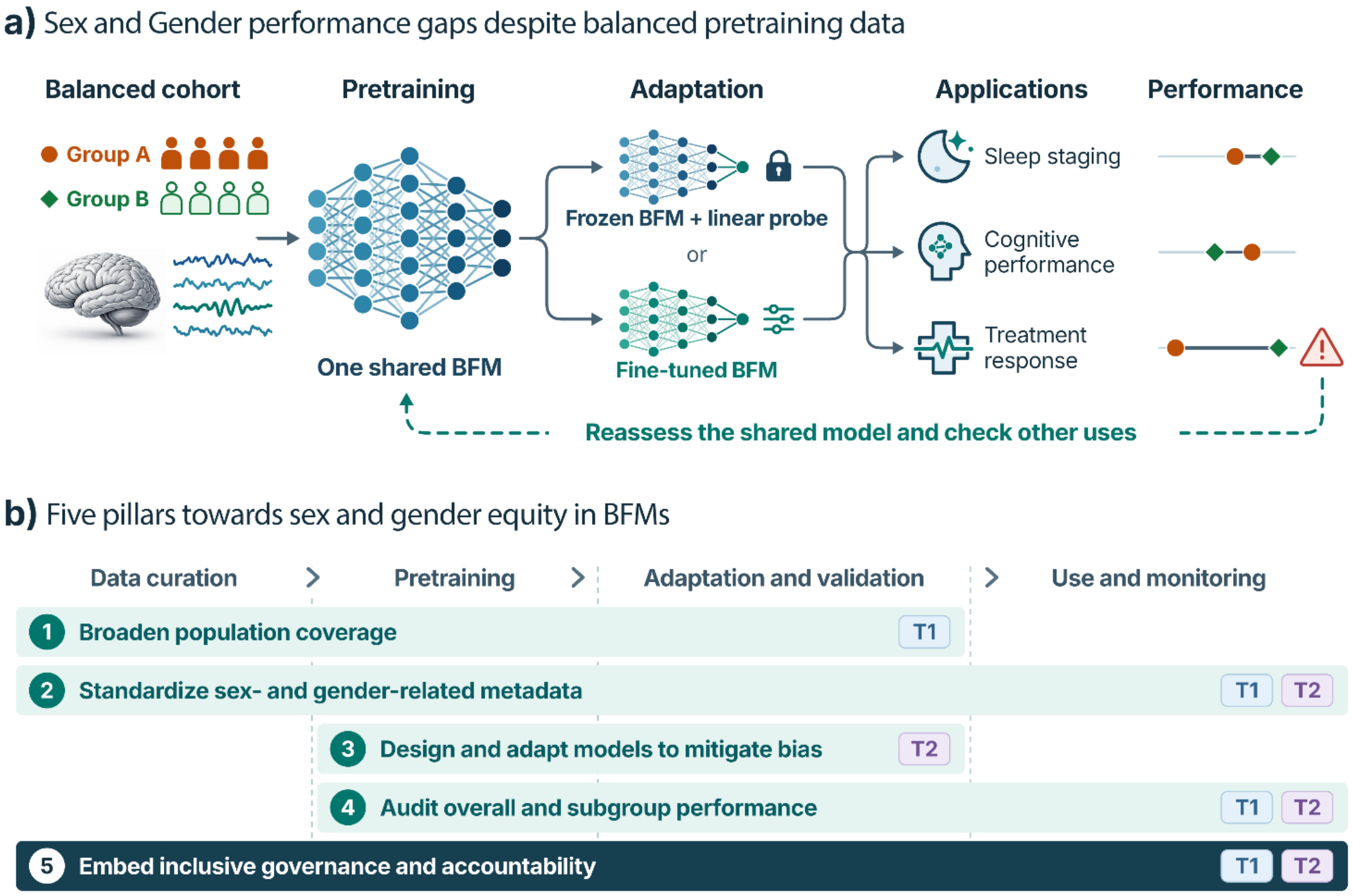

**Figure 4. A five-pillar roadmap for sex and gender equity across the brain foundation model lifecycle.** **a,** Performance disparities despite balanced pretraining. A single brain foundation model (BFM) can support multiple applications, either through linear probing of frozen embeddings or through fine-tuning. Even when two groups are equally represented during pretraining, the magnitude and direction of performance disparities may vary across applications. In this hypothetical example, circles and diamonds indicate group-specific performance, with higher values to the right. A disparity detected in one application should prompt investigation

of its causes and reassessment of other applications sharing the same pretrained model (dashed arrow). **b,** Five complementary pillars for intervention. Horizontal bands indicate the stages at which each pillar principally applies. T1 and T2 identify the two potential sources of inequity (failure types 1 and 2) addressed by each intervention (cf. Fig. 2). Inclusive governance and accountability underpin the entire lifecycle.

| Pillar | Primary responsibility | Recommended actions |
| --- | --- | --- |
| **Pillar 1<br>Broaden population coverage** | Data providers, BFM developers and research consortia | Assess population coverage during pretraining, considering how sex and gender intersect with age, health status and other relevant characteristics. Distinguish documented underrepresentation from unknown coverage. Prioritize targeted recruitment, data sharing and independent validation in populations for whom evidence remains limited. |
| **Pillar 2<br>Standardize sex- and gender-related metadata** | Data providers, BFM developers and downstream researchers | Document how sex- and gender-related variables were defined, measured and recorded, including the extent of missing information. Distinguish recorded sex, self-reported gender identity and directly measured exposures, such as hormone therapy. Specify which variables are collected for equity assessments and which are supplied as model inputs. |
| **Pillar 3<br>Design and adapt models to mitigate bias** | BFM developers and downstream researchers | Investigate how pretraining objectives, model architectures and learning strategies influence the representation of neural variation across populations. Evaluate whether conditioning on relevant metadata or targeted fine-tuning reduces disparities. Explore emerging approaches, such as concept unlearning, while assessing whether scientifically and clinically informative variation is preserved. |
| **Pillar 4<br>Audit performance throughout the model lifecycle** | BFM developers, downstream researchers and clinical teams | Assess intrinsic and extrinsic bias. Compare performance across populations and quantify the benefits of pretraining and fine-tuning relative to training from scratch (Fig. 3). Report subgroup sample sizes, performance estimates and uncertainty. Assess calibration where appropriate and monitor disparities following deployment and model updates. |
| **Pillar 5<br>Embed inclusive governance and accountability** | Research institutions, funders, developers, clinical organizations and affected communities | Involve women and gender-diverse individuals in defining research priorities, evaluation criteria and acceptable risks. Establish responsibilities for investigating disparities, communicating limitations and implementing corrective measures. Investigate whether disparities identified in one application recur in others built on the same pretrained model. |

**Table 1. A five-pillar roadmap for sex- and gender-aware brain foundation models.** The five pillars translate potential sources of sex and gender inequity into recommended actions spanning data collection, pretraining, adaptation, evaluation and deployment. Responsibilities are shared across stakeholders and may evolve throughout the model lifecycle (Fig. 4). Proposed mitigation strategies should be evaluated empirically for each intended application.

## 6. Conclusion

Ensuring that pretraining datasets adequately reflect the sex and gender diversity of the populations they are intended to serve is essential. Yet even perfectly balanced datasets cannot guarantee equitable brain foundation models. A BFM may capture predictive neural variation more faithfully in one population than in another. Even when it overlooks the same neural feature in both populations, its loss may have greater consequences for one than for the other.

What gives these risks particular urgency is the very principle on which foundation models are built. A single pretrained model is designed to provide the basis for numerous scientific and clinical applications, many of which may be unforeseen at the time of pretraining. Consequently, a bias embedded in a single model could propagate across an entire generation of research and clinical tools.

The implications extend to the production of scientific knowledge itself. Consider several research groups independently investigating the relationship between brain activity and cognitive performance using different datasets but the same pretrained BFM. If its representations consistently obscure a predictive neural feature in one population, each study may fail to detect an association present in the underlying recordings. What appears to be a reproducible difference between populations could therefore reflect a shared limitation of the model.

We call for an internationally coordinated effort to broaden population coverage, harmonize sex- and gender-related metadata and establish shared benchmarks for equitable transfer. As BFMs become increasingly embedded in the infrastructure of neuroscience and clinical medicine, we must establish whose brains these models learn from, what they learn to represent and, ultimately, who benefits from what they learn.

**Author Contributions |** K.J., V.H., M.L., T.M. , I.R. and R-P.J. wrote the main manuscript text, K.J., V.H. and R-P.J. prepared the figures. All authors reviewed the manuscript.

**Funding |** K.J. was supported by funding from the Natural Sciences and Engineering Research Council of Canada (NSERC) and the Canada Research Chairs Program; V.H. was supported by funding from the Canadian Institutes of Health Research (CIHR); R.-B. J. received funding from the Canadian Institutes of Health Research (CIHR) and held a Sex and Gender Science Chair from 2020 to 2024 that fostered first exchanges.

**Acknowledgements |** The authors thank Philipp Thölke and Hamza Abdelhedi for valuable discussions that helped shape aspects of this Perspective.

**Use of generative AI |**The authors used generative AI tools from OpenAI and Anthropic, and the NounProject to assist with language and grammar, and harmonizing the visual style of the figures. All content was reviewed and verified by the authors, who take full responsibility for the final manuscript.

**Conflict of Interest |** The authors declare no conflicts of interest.

# Glossaries and boxes

| Term | Definition |
| --- | --- |
| **Foundation models (FMs)** | AI models pretrained on large, diverse datasets to learn general representations that can be reused across a wide range of applications. Large language Models (LLMs) are a popular example of a foundation model. |
| **Brain foundation models (BFMs)** | Foundation models pretrained on brain recordings or scans (e.g. MRI, fNIRS, EEG or MEG) to learn general representations of brain structure or function. |
| **Pretraining** | The initial training phase during which a model learns patterns and relationships in data that may prove useful across multiple applications. |
| **Self-supervised learning (SSL)** | A training approach that enables models to learn the underlying structure of data without human-provided labels. For example, by learning to reconstruct hidden segments of EEG recordings from surrounding activity, a model can discover how brain signals are organized across space and time. |
| **Embeddings** | Numerical representations of input data that capture features learned by a model. A BFM can, for instance, encode a multichannel EEG recording as a vector of numbers. |
| **Latent space** | The multidimensional space in which embeddings are organized. Proximity between embeddings can reflect similarities in the features captured by the model. |
| **Downstream tasks** | Specific applications of a pretrained model, such as seizure detection, sleep staging, cognitive-state decoding or treatment response prediction. |
| **Frozen feature extraction and linear probing** | A frozen model generates embeddings without updating its parameters. Training a linear predictor on these embeddings to assess what information they contain is known as linear probing. |
| **Fine-tuning** | Adapting a pretrained model to a downstream task by updating some or all of its learned parameters using new data. |
| **Training from scratch** | Training a model directly on the target task, starting from randomly initialized parameters. This provides a baseline for assessing the benefits of pretraining. |

**Glossary 1. AI and Brain Foundation Model Terms.** Definitions of key AI concepts relevant to building Foundation Models and their application to brain data.

**Glossary 2. Sex and gender terminology and implications for artificial intelligence**

| Term | Definition | AI considerations |
| --- | --- | --- |
| **Biological sex** 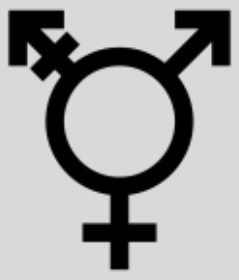 | A multidimensional construct encompassing chromosomal patterns, endogenous hormone profiles, reproductive anatomy and secondary sex characteristics. Although sex is typically assigned at birth based on external genital appearance, these attributes reflect dynamic interactions among genetic, endocrine and physiological systems. They vary across individuals, including those with intersex variations, and may change throughout life with development, ageing, medical interventions and health conditions. Social, clinical and scientific contexts shape how these attributes are recognized, classified and interpreted. | Biomedical and neuroimaging training datasets (e.g. EEG, MEG, fMRI) may systematically underrepresent sex-linked physiological patterns or reduce sex to a binary variable. This can obscure sex-specific neurobiological signals, distort clinical risk estimates and bias diagnostic and predictive outputs. |
| **Gender identity** 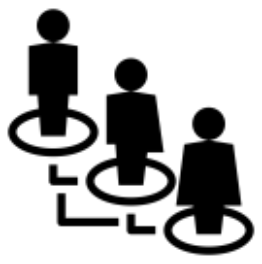 | How individuals understand, experience and situate themselves among the masculinities, femininities and gender identities available in their cultural and historical context. Gender identity develops within a social environment shaped by gender norms and expectations. How others affirm, constrain or discourage that identity can influence its outward expression. | AI systems can inaccurately infer, misclassify or erase gender identity by imposing binary categories, inferring gender from names or voices, or excluding transgender and nonbinary identities from training data. This can lead to exclusion, misrecognition and downstream harms in clinical decision support and other technologies. |
| **Gender roles** 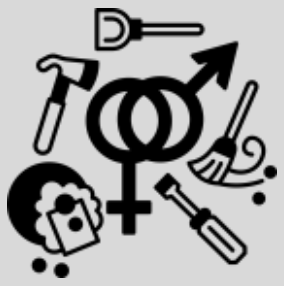 | Culturally prescribed and socially sanctioned expectations of behaviour and responsibility associated with sex classification and gender identity. They shape individual actions, opportunities, domestic and family responsibilities, access to resources and participation in education, work and civic life, often reinforcing unequal distributions of labour, power and social value. | AI development and deployment can reinforce stereotypes linking women to caregiving and men to leadership. Gendered expectations can influence hiring and educational recommendations or bias how clinical algorithms interpret symptoms, stress exposure and caregiving burden. |
| **Gender relations** 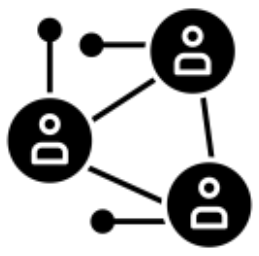 | Patterns of interaction through which ascribed or perceived gender shapes authority, autonomy, freedom of movement and decision-making power. Across romantic, sexual, familial, domestic, workplace and institutional relationships, these patterns influence how individuals treat, value and constrain one another. | Gender relations shape who designs, governs and benefits from AI systems and how users interact with AI agents. Power imbalances may arise when marginalized genders have limited influence over model design, AI-mediated clinical encounters privilege certain voices or algorithmic decisions disproportionately restrict the autonomy of particular gender groups. |
| **Institutionalized gender** 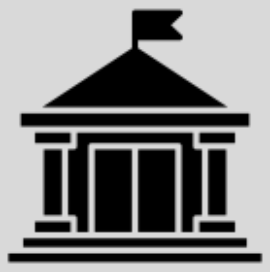 | The systemic organization of power, norms and resources within political, economic, cultural, educational, religious, media and social institutions that defines, reproduces and legitimizes differential treatment based on sex or gender. Often invisible, occupational segregation, gender pay inequities, normative representations, behavioural policing and normalized unequal expectations shape life trajectories and encourage individual and collective conformity to prevailing gender norms. | Funding priorities, benchmark datasets, regulatory frameworks and governance structures can favour one-size-fits-all models, normalize binary sex and gender classifications and marginalize transgender and nonbinary populations. These mechanisms can amplify historical inequities across healthcare, neuroscience and public policy. |

**Glossary 2. Sex and Gender Terms and related Considerations in the Artificial Intelligence Ecosystem.** Adapted from Greaves and Ritz[11].

## Legal dimensions of sex and gender inequity in Brain Foundation Models

Sex and gender biases in BFMs may have legal consequences when these models inform healthcare decisions. Although legal protections vary across jurisdictions, discrimination on grounds such as sex, gender identity or sexual orientation may arise even in the absence of discriminatory intent. Seemingly neutral practices can disproportionately disadvantage protected groups, a phenomenon known as adverse impact discrimination, also referred to as disparate impact[46]. This distinction is particularly relevant to BFMs. Consider a clinical tool that uses the same pretrained model and decision threshold to identify patients requiring specialist assessment. If the model systematically underestimates risk in women, fewer women may receive timely referrals than men with comparable clinical needs. Such disparities could arise from inadequate population coverage (Type 1 failure) or from the unequal consequences of information loss during representation learning (Type 2 failure). A disparity in predictive performance alone does not establish unlawful discrimination. Assessing potential discrimination requires examining how a system operates in practice and how its use affects individuals and communities. The experimental framework proposed here can help identify the mechanisms contributing to such disparities and inform efforts to mitigate them.

**Box 1. When identical treatment produces unequal outcomes.** Legal dimensions of sex and gender inequity in BFMs